\documentclass[lettersize,journal]{IEEEtran}
\usepackage{amsmath,amsfonts}
\usepackage{algorithmic}
\usepackage{array}
\usepackage[caption=false,font=normalsize,labelfont=sf,textfont=sf]{subfig}
\usepackage{subcaption}
\usepackage{textcomp}
\usepackage{stfloats}
\usepackage{url}
\usepackage{graphicx}
\usepackage{algorithm}
\def\BibTeX{{\rm B\kern-.05em{\sc i\kern-.025em b}\kern-.08em
    T\kern-.1667em\lower.7ex\hbox{E}\kern-.125emX}}
\usepackage{balance}
\DeclareMathOperator*{\argmax}{argmax}
\begin{document}

\title{First Order Propagation Methods for Power Allocation in Multi-Layer Repeater Networks}

\author{Johan Siwerson, Johan Thunberg \\
Department of Electrical and Information Technology (EIT) Lund University, SE-22100 Lund, Sweden\\
E-mail: johan.siwerson@eit.lth.se, johan.thunberg@eit.lth.se
\thanks{Presented at the 2026 IEEE 27th International Workshop on Signal Processing and Artificial Intelligence for Wireless Communications (SPAWC 2026). Accepted for publication in the conference proceedings. This work was partially supported by the Wallenberg AI, Autonomous Systems and Software Program (WASP) funded by the Knut and Alice Wallenberg Foundation, and ELLIIT.}
}

\maketitle

\begin{abstract}
In this paper, we address coverage improvement via multi-hop repeaters organized in groups or layers. Assuming narrowband communication and TDD, we consider a family of first order methods for local optimization of repeater power allocation/selection under power constraints, which resemble gradient descent or backpropagation in deep learning. For these iterative methods,  we evaluate and compare SNR gains, per-iteration complexity, monotonic improvement and convergence speed. We evaluate efficient recursive implementations of gradient ascent on unit spheres with exact line search as well as step-size-free methods for optimization over discrete sets for example when only a subset of the repeaters shall be active with maximum power. Numerical simulations show the gains and monotonic increase of SNR. For a limited system model, this work aims to provide an algorithmic foundation for further studies on more challenging multi-user scenarios with interference. 

\end{abstract}


\section{Introduction}
\label{sec:introduction}
\IEEEPARstart{T}{o} meet increasing demands on coverage and capacity, network-controlled repeaters have been suggested for network coverage extension~\cite{3gpp_ncr, wen2024shaping} to complement or augment D-MIMO~\cite{spectral_eff_D_mimo,haliloglu2023distributed} and work alongside technologies such as large intelligent surfaces~\cite{hu2018beyond}. By integrating repeaters into a D-MIMO framework, repeater assisted MIMO (RA-MIMO) may enhance channel diversity and coverage while maintaining the benefits of spatial multiplexing~\cite{saras_paper}. Repeaters, which amplify and forward signals, could be strategically deployed to extend the reach at a low cost and complexity in a distributed network.

In such amplify-and-forward relay systems, optimization of amplifications~\cite{sanguinetti2012tutorial} is key to accomplishing various objectives. 
Recently, a max-min amplification method was proposed for RA-MIMO and compared to cell-free Massive MIMO (cfmMIMO) in terms of user fairness and repeater energy efficiency~\cite{topal2025fair}. In~\cite{tsai2010capacity} capacity scaling was investigated in repeater-aided MIMO systems in line-of-sight (LOS) environments. In addition to the optimization objectives for repeater amplification/control mentioned above, these settings present further challenges, one of which is ensuring network stability in the presence of feedback~\cite{larsson_stability}.

\begin{figure}
    \centering
    \includegraphics[width=0.36\textwidth]{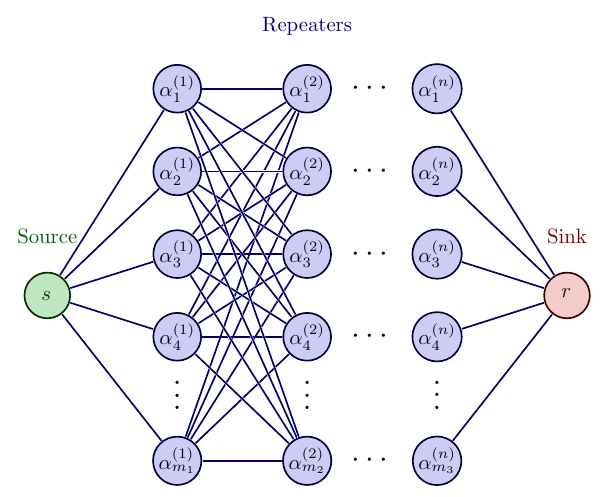}
    \caption{System model of a multi-layer repeater network with a single base station (green), $n$ repeater layers (purple) and a single user (red).}
    \label{fig:dag_model}
\end{figure}

In this paper we consider simple amplify-and-forward repeaters in groups spatially separated. If the repeaters in each group comprise a line formation, they can be seen as forming a layer, where the repeater amplifications (or gains) can be controlled or allocated under power constraints via local optimization to improve a common objective such as SNR. This setting is illustrated in Fig.~\ref{fig:dag_model} where three layers with varying amount of repeater nodes are shown in the middle (purple),  base station BS node is shown on the left (green) and UE-nodes are shown on the right (red). 

For a limited system model with narrowband communication and time division duplex (TDD), the system may be viewed as a complex-valued dual to a deep neural network. With this analogy, subject to power constraints, positive repeater-amplifications correspond to activation functions and shall be locally optimized over compact sets. Repeater amplifications are iteratively locally optimized layer-by-layer in a forward-backward manner in the spirit of backpropagation for deep neural networks~\cite{rumelhart1986learning}. We introduce a family of first-order such propagation methods and provide the computational complexity thereof. We start with gradient ascent over unit spheres with exact line search and then, by using channel gain as a surrogate for SNR, consider gradient-free approaches where repeater amplifications are selected over positive and even discrete sets. 

The contribution of this work is twofold. First, we provide an algorithmic foundation on first order propagation methods for further studies including channel estimation and more challenging multi-user MIMO scenarios with presence of interference. Secondly, we show via simulations how these methods can be used to improve SNR.


\section{System Model}\label{subsec:system_model}

Our system model contains a base station (BS) serving a single user equipment (UE) via interconnected layers of amplify-and-forward repeaters. Narrowband communication over sufficiently time non-selective and frequency flat channels is assumed. The structure of the multi-layer repeater network may be captured by a  directed acyclic graph (DAG) for downlink (DL) and the reversed such DAG-graph for uplink (UL). There are $n$ layers of repeater nodes separating transmitter(s) and receiver(s), see Fig.~\ref{fig:dag_model}, where DL is visualized. Each layer of repeaters $i$ comprises a group of $m_i$ static repeaters indexed by the number of hops from the BS in DL. In Fig.~\ref{fig:dag_model} repeater locations are collinear and can be seen as a layer. The system may be viewed as a relay network. We consider the network in isolation without external dependencies and interference. We assume no self-interference and no inter-relay interference beyond consecutive layers. The latter can be motivated if layers are sufficiently spatially separated or if conservative TDD scheduling is used where communication only occurs for one pair of consecutive layers in turn. This assumption should be interpreted as an idealized synchronized narrowband model. In practice, guard intervals must cover propagation and repeater processing delays, and Channel State Information (CSI) signaling introduces overhead. These effects, as well as robustness to CSI errors, are outside the scope of this algorithmic study.

In the network, the $j$'th repeater node in layer $i$ has a corresponding weight $\alpha^{(i)}_j \in \mathbb{C}$, comprising what we refer to as its amplification. We define
\begin{align}
\label{eq:def:D}
    \bold{D}_i & = \text{diag}(\boldsymbol{\alpha}^{(i)}), \quad   \boldsymbol{\alpha}^{(i)}  = [\alpha_{1}^{(i)}, \alpha_{2}^{(i)}, \ldots, \alpha_{m_i}^{(i)})]^T,
\end{align}
for each $i \in \{1,2, \ldots, n\}$. Here $\text{diag}(\boldsymbol{\alpha}^{(i)})$ is the diagonal matrix whose diagonal comprises $\boldsymbol{\alpha}^{(i)} \in \mathbb{C}^{m_{i}}$. In the context of (square) matrix inputs, $\text{diag}(\cdot)$ returns the (column) vector which comprises the diagonal of the input matrix. 

Assuming all amplifications are set to $1$, the vector $\bold{H}_{1,0} \in \mathbb{C}^{m_{1} \times 1}$ contains the channels between BS and repeater layer 1; the matrix $\bold{H}_{i+1,i} \in \mathbb{C}^{m_{i+1} \times m_{i}}$, for $i \in \{1,2, \ldots, n-1\}$, contains the pairwise channels between repeater layer $i$ and repeater layer $i+1$; and the vector $\bold{H}_{n+1,n} \in \mathbb{C}^{1 \times m_n}$ contains the channels between repeater layer $n$ and the UE. For notational convenience we represent all these objects as matrices (of different sizes).

The total SISO channel ${h}_{\text{tot}} \in \mathbb{C}$, or simply the channel for transmission between BS and UE, is given by a  chain of matrix products 
\begin{equation}
\label{eq:h_tot}
    {h}_{\text{tot}} = \bold{H}_{n+1,n} \bold{D}_{n}\bold{H}_{n,n-1} \bold{D}_{n-1} \cdots \bold{H}_{3,2} \bold{D}_2 \bold{H}_{2,1}\bold{D}_1 \bold{H}_{1,0},
\end{equation}

Here we assume amplify-and-forward transmission of symbols with unit (discrete-time) time-delay for the transmission of a symbol between a pair of subsequent layers.  Channels are assumed static during a sufficiently long period of consecutive transmission of symbols. For DL, the transmission of a symbol from BS to UE is captured by

\begin{align}
\label{eq:main_sys_model}
 y  =~& h_{\text{tot}}x + w_{\text{tot}}, 
 \end{align}
 where $y$ is the received symbol, and $ w_{\text{tot}}$ is the receiver noise. 
If reciprocal channels are assumed, $y  =~ h_{\text{tot}}^Tx + w_{\text{UL,tot}}$, where $w_{\text{UL, tot}}$ is the receiver noise for UL. We will henceforth consider DL-transmission without requirement on reciprocal channels. The methods introduced later on can be (up to notation) equivalently used for UL-transmission, where corresponding UL $\boldsymbol{\alpha}^{(i)}$-vectors are selected. 
 
Now, the receiver noise is given by 
 \begin{align}
 \label{eq:wDL}
 w_{\text{tot}} =~& \sum\limits_{i=1}^{n}\left(\prod\limits_{j=i}^{n}\bold{H}_{j+1,j}\bold{D}_j\right)\bold{w}_{i}  +  w_{n+1},
\end{align}
where $\bold w_i~\sim~\mathcal{C}\mathcal{N}(\bold{0}_{m_i}, \sigma_{i}^2\bold{I}_{m_i})$ is the receiver noise for layer $i \in \{1,2, \ldots, n\}$. $\bold{0}_{m_i}$ is the vector of length $m_i$ with all elements equal to $0$ and $\sigma_i$ is the variance for the noise at layer $i$, $w_{n+1}~\sim \mathcal{C}\mathcal{N}(0, \sigma_{n+1}^2)$ and $ w_{0}~\sim \mathcal{C}\mathcal{N}(0, \sigma_{0}^2)$ is receiver noise at UE and BS, respectively.

It holds that $w_{\text{tot}} \sim~\mathcal{C}\mathcal{N}(0, \sigma_{\text{tot}}^2)$, where 
\begin{align}
    \label{eq:sigma_DL}
    \sigma_{\text{tot}}^2 & = \sum\limits_{i=1}^{n}E\Bigg(\Bigg |\left(\prod\limits_{j=i}^{n}\bold{H}_{j+1,j}\bold{D}_j\right)\bold{w}_{i}\bigg|^2\Bigg)  + \sigma_{n+1}^2, 
\end{align}

The signal-to-noise ratio (SNR) is given by  
\begin{equation}
    \label{eq:SNR:1}
    \text{SNR} = \frac{|h_{\text{tot}}|^2}{\sigma_{\text{tot}}^2}. 
\end{equation}

Let $P^{(i)}_{\text{in},k} = |[\bold{H}_{i,0}]_k|^2P_0$, which is the average power of the received, or incoming, signal at repeater $k$ in layer $i$. Here $P_0$ is the average power at BS and $[\bold{H}_{i,0}]_k$ is the $k$'th element of $\bold{H}_{i,0}$. Let $P^{(i)}_{\text{max},k}$ be the maximum average power that can be used for repeater $k \in \{1, 2, \ldots, m_i\}$ at layer $i \in \{1,2, \ldots, n\}$. The per-repeater power constraint is 
\begin{align}
    \label{eq:power:1}
    (\alpha_k^{(i)})^2(P^{(i)}_{\text{in},k}+\sigma_k^2) & \leq P^{(i)}_{\text{max},k}
\end{align}
for all $i$ and $k$. In a more relaxed setting, we have constraints on the total average power used for each layer of repeaters:
\begin{equation}
    \label{eq:power:2}
    \sum_{k = 1}^{m_i}(\alpha_k^{(i)})^2(P^{(i)}_{\text{in},k}+\sigma_k^2) \leq P^{(i)}_{\text{max}},
\end{equation}
where $P^{(i)}_{\text{max}}$ in this context is the maximum allowed average power for all the repeaters in layer $i$.


\section{Problem Formulation}\label{sec:problem}
The problem considered is to introduce and evaluate the performance of, what we refer to as first order propagation methods for iterative local maximization of SNR (see \eqref{eq:SNR:1})  with respect to the $\boldsymbol{\alpha}^{(i)}$-vectors. These methods improve SNR by updating the $\boldsymbol{\alpha}^{(i)}$-vectors layer-by-layer similar to how symbols are sent through the network. By ``first order'' we mean that for each layer, the method utilizes the gradient of the SNR, or a surrogate function thereof, with respect to $\boldsymbol{\alpha}^{(i)}$. These amplifications, i.e., the $\boldsymbol{\alpha}^{(i)}$-vectors, shall be chosen so that one of the constraints on average power are fulfilled, see \eqref{eq:power:1} or \eqref{eq:power:2}. The constraint \eqref{eq:power:1} is stricter than \eqref{eq:power:2} and the optimum for this constraint cannot exceed the optimum for the relaxed per-layer constraint \eqref{eq:power:2}. Quantification of the gap there-between is left as future work.

In the context of constraint sets for the $\boldsymbol{\alpha}^{(i)}$-vectors, we further investigate the effects of restricting these vectors to compact sets, such as spheres, and even to discrete sets. Such additional constraints can be incorporated to tailor the optimization procedure and impose specific conditions, such as restricting activity to a subset of repeaters or enforcing pure amplitude modulation.

Now, for such a propagation method under consideration, 
\begin{align}
    \label{eq:forward:updates}
    \boldsymbol{\alpha}^{(i)} &\gets f(i, \boldsymbol{\alpha}), \quad i \gets i+1 \quad \text{ (forward traversing)} \\
    \label{eq:backward:updates}
    \boldsymbol{\alpha}^{(i)} &\gets f(i, \boldsymbol{\alpha}), \quad i \gets i-1 \quad \text{ (backward traversing)}
\end{align}
where the $f(i,\boldsymbol{\alpha})$-functions or update rules for the $\boldsymbol{\alpha}^{(i)}$'s use gradient information with respect to $\boldsymbol{\alpha}^{(i)}$ of the SNR or a surrogate function thereof. The vector $\boldsymbol{\alpha}$ is defined as $\boldsymbol{\alpha} = [\boldsymbol{\alpha}^{(1)T}, \boldsymbol{\alpha}^{(2)T}, \ldots, \boldsymbol{\alpha}^{(n)T}]^T$. Forward traversal of the network is in the same direction as symbol transmission from BS to UE, whereas backward traversal of the network is in the same direction as symbol transmission from UE to BS. 

In this problem-setting we restrict the attention to the case when $\boldsymbol{\alpha}^{(i)} \in \mathbb{R}^{m_i}$ for all $i$ and also consider (for some methods) the case $\boldsymbol{\alpha}^{(i)} \in (\mathbb{R}^+)^{m_i}$ for all $i$, i.e., pure amplitude modulation. We want to evaluate and compare SNR gains, per-iteration complexity, monotonic improvement and convergence speed. 

\section{First order propagation methods}
In this section, we introduce first order propagation methods by providing update rules \eqref{eq:forward:updates} or \eqref{eq:backward:updates}.

\subsection{Constraint sets}
Given $\{\boldsymbol{\alpha}^{(j)}\}_{j = 1}^{i-1}$, for each layer $i$ let the elements of the compact set $\bar{\mathcal{S}}_i$ be the 
$\boldsymbol{\alpha}^{(i)}$-vectors for which the elements satisfy either \eqref{eq:power:1} or \eqref{eq:power:2}. The compact set $\bar{\mathcal{S}}_i$ (as a function of $\{\boldsymbol{\alpha}^{(j)}\}_{j = 1}^{i-1}$) is the set of allowed $\boldsymbol{\alpha}^{(i)}$-vectors corresponding to, depending on the context, either the per-repeater power constraints \eqref{eq:power:1} or the per-layer power constraints \eqref{eq:power:2}. 

Now, instead of locally optimizing $\boldsymbol{\alpha}^{(i)}$ directly over $\bar{\mathcal{S}}_i$, we may optimize $\boldsymbol{\alpha}^{(i)}$ over other compact $\mathcal{S}_i$-subsets $\{\boldsymbol{\alpha}^{(j)}\}_{j = 1}^{i-1}$ and whose structures allow efficient computations and furthermore introduce secondary constraints on, for example, the number of active repeaters and amplification values. For any such  compact $\mathcal{S}_i$-set there is a positive $\beta_i$ so that $\beta_i\mathcal{S}_i \subset \bar{\mathcal{S}}_i$. If $\mathcal{S}_i \not \subset \bar{\mathcal{S}}_i$, $\beta_i$ is selected so that $\beta_i\mathcal{S}_i \subset \bar{\mathcal{S}}_i$ and the finally computed $\boldsymbol{\alpha}^{(i)}$-vector is obtained by $\boldsymbol{\alpha}^{(i)} \gets \beta_i\boldsymbol{\alpha}^{(i)}$.

\subsection{Gradients of SNR}
Let $\tilde \nabla_{\boldsymbol{\alpha}^{( i)}}\text{SNR}$ denote the Euclidean gradient of $\text{SNR}$ at the point $\boldsymbol{\alpha}_i$. It holds that 
\begin{align}
    \label{eq:gradient}
    \tilde \nabla_{\boldsymbol \alpha^{( i)}}\text{SNR} & = \frac{1}{\sigma^2}\tilde \nabla_{\boldsymbol \alpha^{( i) }} |h_{\text{tot}}|^2 - \frac{|h_{\text{tot}}|^2}{\sigma^4}\tilde \nabla_{\boldsymbol \alpha^{( i) }}\sigma^2,
\end{align}
where $\tilde \nabla_{\alpha^{( i) }}|h_{\text{tot}}|^2$ and $\tilde \nabla_{\alpha^{(i)}}\sigma^2$ is the Euclidean gradient of $|h_{\text{tot}}|^2$ and $\sigma^2$, respectively. These Euclidean gradients are given by 
\begin{align}
    \label{eq:grad:1}
    \tilde \nabla_{\boldsymbol \alpha^{( i)}} |h_{\text{tot}}|^2 = 2\bold Z^{|h_{\text{tot}}|^2}_{ i }\boldsymbol{\alpha}^{( i)}, \quad 
    \tilde \nabla_{\boldsymbol{\alpha}^{( i) }}\sigma^2 = 2\bold Z^{\sigma^2}_{ i }   \boldsymbol{\alpha}^{( i)},
\end{align}
where 
\begin{align*}
    &\bold{Z}^{|h_{\text{tot}}|^2}_{ i }  = \text{Re}\{(\text{diag}(\tilde{\bold{H}}_{i,0}))^H{\tilde{\bold{{H}}}}^H_{n+1,i}\tilde{\bold{{H}}}_{n+1,i}\text{diag}(\tilde{\bold{H}}_{i,0})\},\\
    & \bold Z^{\sigma^2}_{i}  = 
    \sum\limits_{j=1}^{i}\sigma^2_{i}\text{Re}\{  \text{diag}(\tilde{\bold{H}}_{n+1,i}) \tilde{\bold{H}}_{ i, j} \tilde{\bold{H}}_{ i, j}^H(\text{diag}(\tilde{\bold{H}}_{n+1,i}))^H \},
\end{align*}
where matrix products are computed by left-multiplications, and for $n + 1 \geq i_2 > i_1 \geq 0$, 
\begin{align}\label{eq:H_i1i2}
    \tilde{\bold{{H}}}_{i_2, i_1}  & = \prod\limits_{i = i_1}^{i_2 - 1} \bold{H}_{i+1,i}\bold{D}_{i},
\end{align}
which is the channel matrix for transmission between layer $i_1$ and layer $i_2$ with amplifications; $\bold{D}_0 = 1$ 
and $\tilde{\bold{H}}_{i, i} = \bold I_{m_i}$ for all $i$.

\subsection{SGA: gradient ascent on the unit sphere with exact line search}\label{sec:method:1}
Here we assume $\mathcal{S}_i = \mathbb{S}^{m_i - 1}$ for all $i$, which means that each $\boldsymbol{\alpha}^{(i)}$-vector is a point on a unit sphere. The unit sphere allows for an efficient gradient ascent exact-line search procedure that will be explained further down. The obtained $\boldsymbol{\alpha}^{(i)}$-vector is then scaled by some positive $\beta_i$, i.e, $\boldsymbol{\alpha}^{(i)} \gets \beta_i\boldsymbol{\alpha}^{(i)}$, to satisfy with equality the power constraint \eqref{eq:power:1} or \eqref{eq:power:2}  (or some possible other constraint on for example total average power for all layers). 
If the constraint \eqref{eq:power:2} is assumed, the points in $\bar{ \mathcal{S}}_i$ that satisfy the constraint with equality comprise the boundary of an ellipsoid. In this setting we may perform a coordinate change so that optimization over $\bar{\mathcal{S}}_i$ is equivalent to optimization over a unit sphere. However, in what follows, to allow flexibility with regard to the chosen power constraint, we simply assume that $\mathcal{S}_i = \mathbb{S}^{m_i - 1}$, and the subsequently scale the obtained  $\boldsymbol{\alpha}^{(i)}$-vector to satisfy the average power constraint with equality. 

The gradient of $\text{SNR}$ with respect to  $\boldsymbol{\boldsymbol \alpha}_{{i}} \in \mathbb{S}^{m_{ i} -1}$ is 
\begin{equation}\label{eq:main_gradient}
\nabla_{\alpha^{(i)}}\text{SNR}= P_{\boldsymbol{\boldsymbol \alpha}_{ i}}\tilde \nabla_{\alpha^{( i)}}\text{SNR},
\end{equation}
where $P_{\boldsymbol{\alpha}^{( i)}} = \bold I_{m_{ i}} - \boldsymbol{\alpha}^{( i)}(\boldsymbol{\alpha}^{( i)})^T$ 
is the projection matrix that projects vectors onto the tangent space of the unit sphere at the point $\boldsymbol{\alpha}^{(\bar i)}$. 

 Let $\bold R_{ i}$ be the matrix where the first column is $\boldsymbol \alpha^{( i)}$ and the second column is $ \nabla_{\boldsymbol \alpha^{( i)}}\text{SNR}$. Note that $\bold R_{ i}$ is an orthogonal matrix in sense that $\bold R_{ i}^T\bold R_{ i} = \bold I_2$. Gradient ascent with exact line search amount to the following update rule (i.e., the form of the map $f(i, \boldsymbol{\alpha})$):
 \begin{equation}\label{eq:update:alpha:1}
     \bold \alpha^{( i)} \gets \bold R_{ i} \bold \xi
 \end{equation}
where $\boldsymbol \xi \in \mathbb{S}^1$ is a unit (column) vector of length 2 that shall be optimally selected as a point on the unit circle. This corresponds to maximizing a generalized Rayleigh quotient:
\begin{equation}\label{eq:Rayleigh}
    \max_{\bold \xi \in \mathbb{S}^1} \frac{\boldsymbol \xi^T \bold R_i^T{\bold{Z}}^{|h_{\text{tot}}|^2}_{ i}\bold R_i\boldsymbol \xi}{\boldsymbol \xi^T\bold R_i^T\bold (\bold Z^{ \sigma_{\text{DL}}}_{ i}  + \tilde \sigma_{i}^2\bold I_{m_i})\bold R_i\boldsymbol \xi},
\end{equation}
where $\tilde \sigma_{i}^2 = \sum_{j = i+1}^{n+1}\sigma_j^2\tilde{\bold{H}}_{n+1,i}\tilde{\bold{H}}_{n+1,i}^H$. 
The problem \eqref{eq:Rayleigh} is efficiently solved using, for example, Cholesky factorization. A suitable convergence criterion for when to stop iterating over layers is that sufficiently small improvement of SNR has been observed for two consecutive layers. 

\subsection{SSA: stochastic ascent on the unit sphere}\label{sec:method:2}
We may explore more ascent directions at the expense of slower convergence, by choosing the second column of $\bold R_i$ (introduced in Section~\ref{sec:method:1}) as a random unit vector orthogonal to $\boldsymbol \alpha^{( i)}$ and then solve \eqref{eq:Rayleigh} and update $\bold \alpha^{( i)}$ via \eqref{eq:update:alpha:1}. We refer to this procedure as stochastic ascent on the unit sphere. Since a random direction is chosen (the random second column of $\bold R_i$), a suitable convergence criterion is that a sufficiently small improvement of the SNR objective has been observed for a greater number than 2 consecutive layers. 

\subsection{CGO: channel gain as a surrogate for SNR}\label{sec:method:3}
Gradient ascent and stochastic ascent over unit spheres allows for monotonic improvement of the objective. But, a similar strategy does not work for other (possibly more challenging) $\mathcal{S}_i$-sets such as non-negative discrete sets, where for example only a subset of the repeaters shall be optimally assigned to be active with non-negative amplitude amplification. 

From a computational perspective, under the conservative assumption that $\tilde{\bold{H}}_{n,i}$ and all the $\tilde {\bold{H}}_{i,j}$'s are known at layer $i$ (i.e., they are already updated/computed) the computational complexity for computing $\bold Z^{\sigma^2}_{ i }   \boldsymbol{\alpha}^{( i)}$ is $\sum_{j = 1}^{i} \mathcal{O}(m_jm_i)$. 

Assuming known channel matrices, the computation of the vector $\bold{Z}^{|h_{\text{tot}}|^2}_{ i }\boldsymbol{\alpha}^{(i)}$ is only $\mathcal{O}(m_i)$. The computational bottleneck in this context is to update the channel matrices $\bold{H}_{i,0}$ and $\bold{H}_{n+1,i}$ used in the expression for $\bold{Z}^{|h_{\text{tot}}|^2}_{ i }$. However, those can be recursively updated layer by layer with computational complexity $\mathcal{O}(m_{i-1}m_i)$ for forward traversing of layers (see \eqref{eq:forward:updates}) and $\mathcal{O}(m_im_{i+1})$  for backward traversing of layers (see \eqref{eq:backward:updates}).

Motivated by the above, as an alternative to the problem of maximizing SNR for each  $\boldsymbol \alpha^{( i)}$-vector, we now consider the problem of maximizing the channel gain for each $\boldsymbol \alpha^{( i)}$-vector. Formally, 
\begin{align}      
\label{eq:maxSNR}
\mathop{\textnormal{maximize}}\limits_{\boldsymbol{\alpha}^{(i)} \in \mathcal{S}_i ~\forall i}~|h_{\text{tot}}|^2,
\end{align}
where the $\mathcal{S}_i$-sets are compact. In essence we are here maximizing the numerator of the SNR expression as surrogate for SNR. It holds that $|h_{\text{tot}}|^2 = \boldsymbol{\alpha}^{(i)T}\bold{Z}^{|h_{\text{tot}}|^2}_{ i }\boldsymbol{\alpha}^{(i)}$. A step-size-free approach that exploits this structure and guarantees monotonic improvement of  $|h_{\text{tot}}|^2$ is to update $\boldsymbol{\alpha}^{(i)}$ as follows:
\begin{equation}
\label{eq:polarnet:update}
    \boldsymbol{\alpha}^{(i)} \gets \argmax\limits_{\tilde{ \boldsymbol{\alpha}} \in \mathcal{S}_i}\:\tilde{ \boldsymbol{\alpha}}^T\left(\bold{Z}^{|h_{\text{tot}}|^2}_{ i }\boldsymbol{\alpha}^{(i)}\right),
\end{equation}
where $\bold{Z}^{|h_{\text{tot}}|^2}_{ i }\boldsymbol{\alpha}^{(i)}$ is, up to scale, the gradient for $|h_{\text{tot}}|^2$ with respect to $\boldsymbol{\alpha}^{(i)}$. 

The computational complexity, as previously outlined, is substantially lower than for methods using the full gradient of SNR with respect to $\boldsymbol{\alpha}^{(i)}$. The update rule \eqref{eq:polarnet:update}, can be efficiently implemented for various choices of $\mathcal{S}_i$-sets. We here provide a selection of such sets. We remind that each $\mathcal{S}_i$-set (or rather each updated $\boldsymbol{\alpha}^{(i)}$) should be scaled to satisfy the (chosen) constraints on average power utilization. 

\begin{enumerate}
    \item $\mathcal{S}_i = \{\boldsymbol \alpha \in (\mathbb{R}^+)^{m_i}: \|\boldsymbol{\alpha}\|_2 \leq 1\}$, where 
    \begin{equation}
    \boldsymbol{\alpha}^{(i)} \gets \frac{\text{ReLU}(\bold{Z}^{|h_{\text{tot}}|^2}_{ i }\boldsymbol{\alpha}^{(i)})}{\|\text{ReLU}(\bold{Z}^{|h_{\text{tot}}|^2}_{ i }\boldsymbol{\alpha}^{(i)})\|_2}
    \label{l2-update}
\end{equation}
is obtained in $\mathcal{O}(m_i)$ computational time. Here,  $\text{ReLU}(\bold x) = \max\{\bold{0}, \bold{x}\}$ is done element-wise for a real vector $\bold x$. This is the restriction of the unit sphere to the non-negative sphere (non-negative orthant). 
\item $\mathcal{S}_i = \{\boldsymbol \alpha \in (\mathbb{R}^+)^{m_i}: \|\boldsymbol{\alpha}\|_{\infty} \leq 1\}$, where
\begin{equation}
    \boldsymbol{\alpha}^{(i)} \gets \text{sgn}^+(\bold{Z}^{|h_{\text{tot}}|^2}_{ i }\boldsymbol{\alpha}^{(i)})
\end{equation}
is obtained in $\mathcal{O}(m_i)$ computational time. Here, $\text{sgn}^+(x)$ is equal to $1$ if $x > 0$ and otherwise $0$. 
$\text{sgn}^+(\bold x)$ is the element-wise extension for a real vector $\bold x$. 
\item $\mathcal{S}_i = \{\tilde{\boldsymbol{\alpha}} = [\alpha_1, \alpha_2, \ldots, \alpha_{m_i}] \in \{0, 1\}^{m_i}: \sum_{j = 1}^{m_i}\alpha_i \leq  K\}$, where  
\begin{equation}
    \boldsymbol{\alpha}^{(i)} \gets \text{maxK}^+(\bold{Z}^{|h_{\text{tot}}|^2}_{ i }\boldsymbol{\alpha}^{(i)})
\end{equation}
is obtained in $\mathcal{O}(m_i\log(K))$ computational time. Here,
for a real vector $\bold x$ with at least one positive element, $\text{maxK}^+(\bold x)$ is a binary vector where the positive elements correspond to the, at most, $K$ largest elements of $\bold x$. This amounts to selecting at most $K$ repeaters as active in layer $i$. All other repeaters are inactive. It is worth noting that if $K = 1$ for all $i$, only one repeater is active in each layer. In this setting, the problem \eqref{eq:maxSNR} can be treated as longest path problem in the network DAG-graph, which is solved in $\mathcal{O}(\sum_{i = 1}^{n-1}m_{i}m_{i+1})$ computational time.
\end{enumerate}


\begin{figure*}[!t]
    \centering
    \subfloat[]{\includegraphics[width=0.32\linewidth]{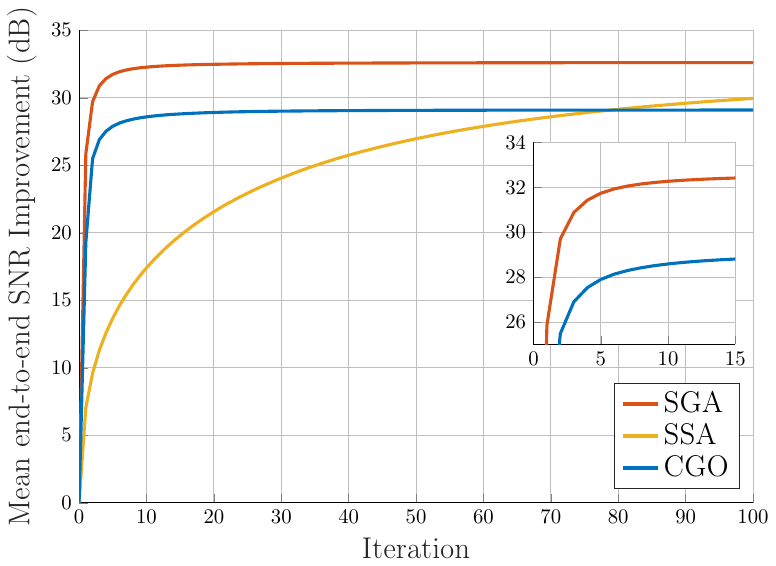}\label{fig:case1}}
    \hspace{1pt}
    \subfloat[]{\includegraphics[width=0.32\linewidth]{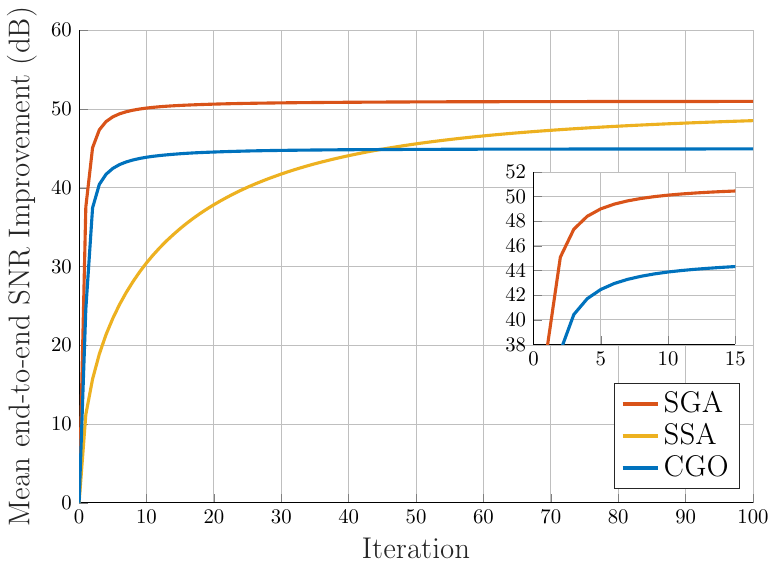}\label{fig:case2}}
    \hspace{1pt}
    \subfloat[]{\includegraphics[width=0.32\linewidth]{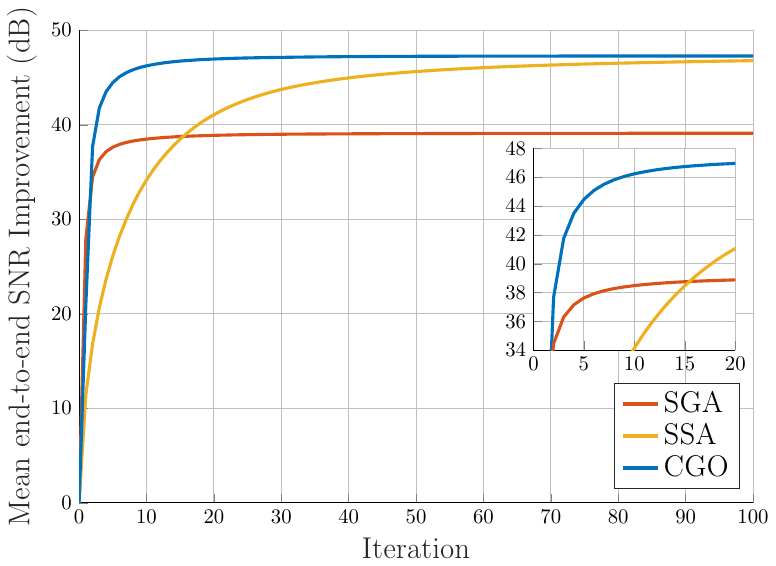}\label{fig:case3}}
    \caption{Mean end-to-end SNR improvement over iteration. (a) Case 1: Shallow and wide network. (b) Case 2: Mid-depth network. (c) Case 3: Deep and narrow network.}
    \label{fig:mean_SNR_improvement}
\end{figure*}

\section{Numerical Results}
\label{sec:num_res}
In this section, we numerically evaluate the methods SGA, SSA and CGO from Section~\ref{sec:method:1} to \ref{sec:method:3}, in terms of end-to-end SNR improvement over random initialization of power and convergence behavior across different network architectures, omitting the direct link between source and sink to isolate the contribution of the repeater network. Unless otherwise stated, CGO uses the nonnegative $\ell_2$-sphere update in \eqref{l2-update}.

We consider a layered amplify-and-forward repeater network with one source and one destination as in Figure~\ref{fig:dag_model}, where repeater layers are equidistantly spaced along the source-destination axis with total distance $L = 200$~m and inter-repeater spacing $5$~m. Inter-layer i.i.d. channels, $\bold{H}_{k}$ are generated using a distance-based Rician fading model. For a channel between two repeaters separated by distance $d$,
\begin{align}
    \nonumber & \bold{H}_k(i,j) = \sqrt{d^{-a}}\Bigg(\sqrt{\frac{K}{K+1}}e^{-j2\pi d} + \sqrt{\frac{1}{K+1}}\bold{h}_{NLoS}\Bigg),\\
    & \bold{h}_{NLoS} \sim \mathcal{CN}(0,1),
\end{align}
with path-loss exponent $a=2.2$ and Rician factor $K=0.5$. The transmitted symbol power is normalized so that $\mathbb{E}\{|x|^2\}=1$ and independent additive noise $\sigma_i^2 = 0.1$ is injected at each layer $i$. The $\boldsymbol{\alpha}^{(i)}$'s are initialized by first  drawing each element from the uniform distribution with $(0,1)$ as support, and subsequently normalizing this vector w.r.t.\ the $2$-norm. 

To assess the behavior of the methods under different network architectures, we consider three types of scenarios. \textbf{Shallow and wide}: $3$ layers, each with $25$-$45$ repeaters. \textbf{Mid-depth}: $6$ layers, each with  $12$-$20$ repeaters. \textbf{Deep and narrow}: $10$ layers, each with $3$-$5$ repeaters. 
Each scenario/experiment is generated as follows. For each layer the number of repeaters is selected uniformly over the range of possible number of repeaters for the type of scenario considered. For each scenario, $10^4$ independent experiments are conducted. Convergence is declared when the SNR improvement is lower than $10^{-8}$ for two consecutive layers. One iteration corresponds to one pass over all layers. 

The mean end-to-end SNR improvement per iteration is shown in Figure~\ref{fig:mean_SNR_improvement} for the three considered scenarios. In all cases, the methods yield substantial gains relative to the random initial power allocation. It can also be seen that SGA achieves the largest SNR improvement of all methods, except for the deep and narrow network scenario. This is likely due to the small parameter space and high noise accumulation in that scenario. CGO performs on par with the other methods and achieves fast convergence, while at the same time being the simplest and most tractable method from a computational complexity standpoint. SSA improves the SNR in all scenarios as well, but its convergence speed is substantially slower than that of SGA and CGO. This is expected, since SSA relies on randomized ascent directions and therefore explore the feasible set less systematically than SGA. However, due to its randomness it might escape poor local optima.

\section{Conclusion and outlook}
In this paper first order propagation methods for power allocation in multi-layer repeater networks were investigated where SNR is locally  optimized with respect to repeater amplifications subject to average power constraints layer by layer in a forward and backward manner. This overall procedure is conducted for gradient ascent on unit spheres, where a generalized Rayleigh quotient maximization problem can be efficiently solved to obtain exact line-search. We further show that propagation methods for maximization of channel gain as a surrogate to SNR, can be used for step-size-free computationally fast optimization over challenging discrete and nonnegative amplification constraint sets, while, in numerical simulations, achieving significant gains in SNR. To show the flexibility of the proposed framework, we consider a variety of different constraint sets for the amplifications. As future work we plan to incorporate constraints on average power more directly in the local optimization, as the current framework, in principle, allows for such incorporation. Another generalization to be considered for future work is to allow for complex amplifications for incorportion of phase modulation.  All-in-all, this work aimed to provide an algorithmic foundation for a limited system model as a stepping stone towards further studies on more challenging multi-user MIMO scenarios with interference.

\bibliographystyle{ieeetr}
\bibliography{refs.bib}

\end{document}